# Exploring Global Climate Projections in a Socioeconomic Context through Guided Storytelling and Population Exposure Analysis

Peter Waldert, Matthias Berger, Elisabeth Kleint, Lukas Schaffer, David Kneidinger, and Tobias Schreck

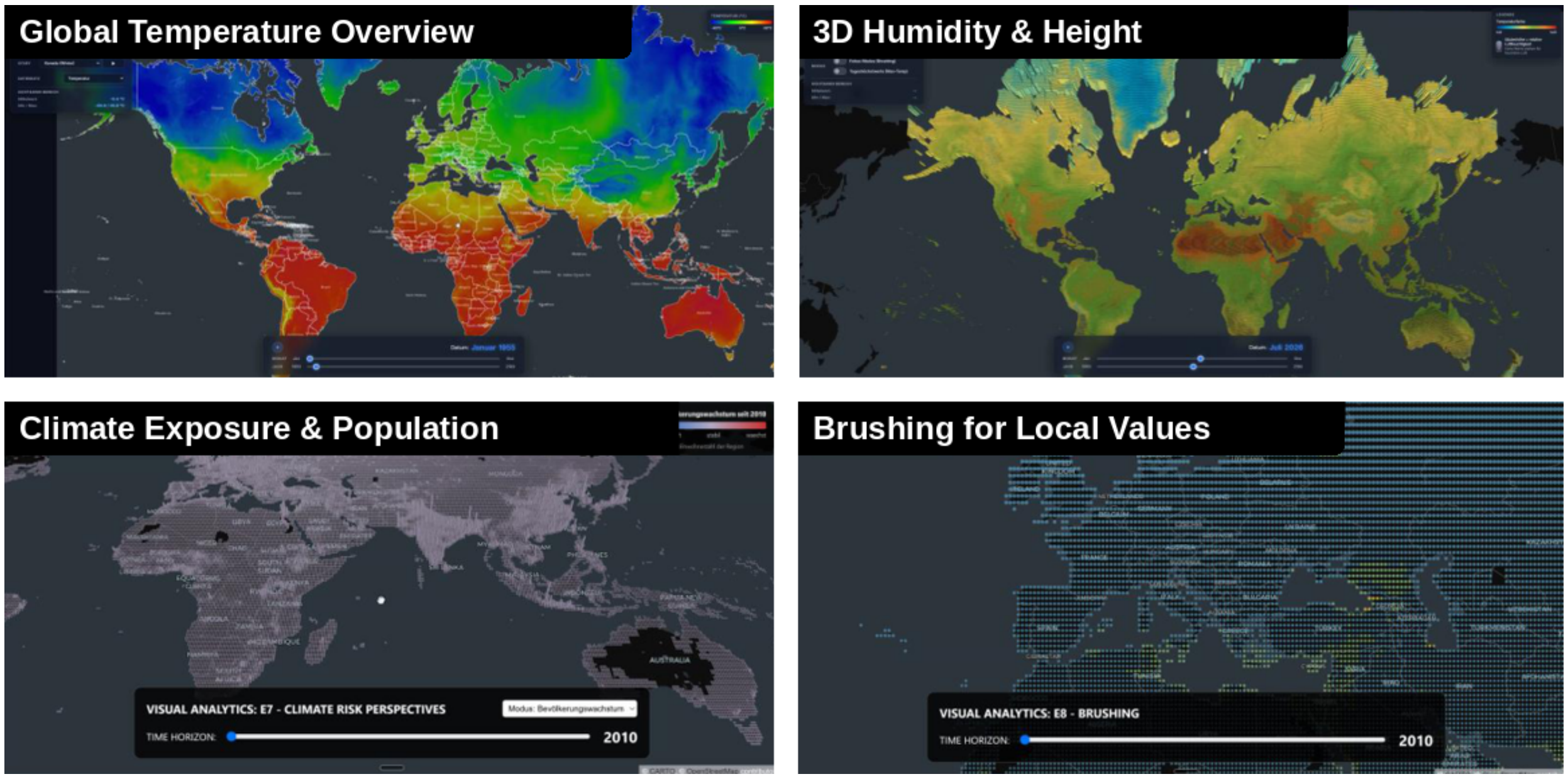

**Figure 1:** *System Overview: The prototype combines global temperature exploration, humidity analysis, 3D visualisation, climate exposure scenarios, guided storytelling and brushing into one interactive visual analytics workflow.*

**Abstract**— This paper introduces an interactive visual analytics prototype for examining the geographical, temporal and multivariate aspects of climate change. The system combines monthly snapshots of projected temperature and humidity with scenario-based population exposure, and supports a global-to-local map workflow, 3D extrusion, guided storytelling and brushing. It supports interpretation by letting users identify long-term warming trends, compare regional humidity and exposure patterns, and move from global overviews to local details without losing analytical context. By pairing free exploration with guided narratives, the tool doubles as a public science communication approach that makes climate projections accessible to non-expert audiences.

## 1 Introduction

Climate change data is difficult to interpret because it is simultaneously spatial, temporal and multivariate. A single static map can represent one point in time, but it cannot convey how conditions change, how temperature relates to humidity, or where human exposure is increasing. The presented approach addresses this by turning climate projections into an environment for interactive exploration.

Users first receive a global overview and can then filter by time, modify variables, zoom from global to regional and local scales, switch to a three-dimensional representation, follow a guided climate story and select regions for local summaries. This workflow follows the Visual Information-Seeking Mantra of overview first, zoom and filter, and then details-on-demand [13, p. 337].

The analytical purpose is twofold. First, the system presents climate trends to enable exploratory reasoning. Second, it facilitates navigation through complex data for non-expert users, allowing them to pose more precise questions without being overwhelmed by the interface.

**Requirements:** **R1** - Global Temperature Overview, **R2** - Humidity Exploration, **R3** - Spatial and Temporal Navigation, **R4** - 3D Climate Visualisation, **R5** - Guided Climate Storytelling, **R6** - Climate Exposure and Economic Perspective and **R7** - Brushing and Local Analysis.

*Peter Waldert, Matthias Berger, Elisabeth Kleint, Lukas Schaffer, and Tobias Schreck are with the Institute of Visual Computing, Graz University of Technology, Graz, Austria. David Kneidinger is with the Wegener Center for Climate and Global Change, University of Graz, Graz, Austria.*

## 2 Background and Related Work

The prototype is grounded in the premise that visual analytics combines computational support with human interpretation. Visual data mining can be defined as an interactive and human-centred process, where data preparation, visual representation, interaction and analytical reasoning constitute an iterative pipeline [14, pp. 2-3]. This is particularly relevant for climate data, where the information of interest is rarely captured by a single number. Users need to examine distributions, compare time periods and relate visual patterns to the questions they are investigating.

Our design is conceptually closest to VIS-STAMP, which combines computational, visual and cartographic methods for spatio-temporal and multivariate patterns. Clustering, sorting, mapping, matrices and interaction can produce an overview, while still allowing users to focus on detailed patterns [5, pp. 1461, 1463]. Our prototype implements a simplified variant of this approach while retaining its core principle that each component provides one analytical perspective and the value lies in their combination. The temperature map gives the perceptual overview, the humidity and 3D modes provide variable comparison, the exposure layer provides social relevance and brushing provides local information.

Temporal investigation constitutes another major requirement. M. O. Ward and Z. Guo state that “for time-series analysis, the questions are: what values, shapes, anomalies and trends appear, and where do they appear” [20, pp. 701-702]. Their shape-space approach is more computational than ours, but its rationale supports the requirement for interactive selection and comparison in temporal data.

In **R6**, we use a diverging cool-to-warm colour scale to visualise population growth and shrinkage. Following K. Moreland’s observation [7, p. 92] that standard rainbow colour maps often obscure data patterns, we chose a red-to-blue scale. This intuitively maps “cool” colours to population decline and “warm” colours to growth [7, pp. 95-96]. While K. Moreland’s work focuses on continuous physical data in general 3D scientific visualisations, our approach adapts this concept by applying the perceptually linear scale to an interactive visual analytics dashboard for discrete demographic trends.

The storytelling component follows E. Segel and J. Heer’s observation [11, pp. 1139-1141] that narrative visualisation must balance author-driven narrative flow with reader-driven investigation. An interactive slide-show architecture guides the user while still allowing independent investigation of the data.

Finally, D. Ceneda *et al.* describe guidance as computer-assisted support that helps users close a knowledge gap during visual analysis, with orienting, guiding, and prescribing representing different degrees of guidance [2, pp. 111-113]. This framework informed the design of our story panel, explanatory cards and constrained navigation.

We also refer to two other systems working on the same data (cf. Section 3): A. Panta *et al.* focus on petascale access and progressive rendering of the raw archive [10], while E. Müller and T. Gerrits use agent-assisted visual analysis to assess multi-criteria regional climate uncertainty [8]. Our prototype targets neither scale nor automated uncertainty assessment, but a transparent, user-driven combination of climatic, demographic and economic perspectives for non-experts. Other work addresses the causes of climate change, e.g., in the high-impact construction industry [18].

## 3 Data

The prototype’s climate component samples the daily NASA Earth Exchange (NEX)-Global Daily Downscaled Projections (GDDP)-Coupled Model Intercomparison Project Phase 6 (CMIP6) archive [16] once per month, taking the values of the mid-month day from 1950 to 2100. We use the ACCESS-CM2 model, with its historical run up to 2014 and the high-emission SSP5-8.5 scenario from 2015 onward. **R1** focuses on temperature as the main variable whereas **R2** adds relative humidity to allow for comparison of heat and moisture. The exposure analysis uses SSP2 population-projection data, based on the downscaled gridded population predictions of Gao [4]. Population values are interpreted together with climatic layers in ten-year steps from 2010 to 2100. Climate and population thus follow different pathways, combining a high-emission climate with a middle-of-the-road demographic trajectory.

For the economic perspective in **R6**, we integrated data from the OECD 2025 Long-Run Economic Scenarios [9]. We map the potential Gross Domestic Product (GDP) per capita, focusing on the period from 2010 onward, to our spatial grid using ISO-3 country codes. To visualise the economic impact of climate change, we compared two baseline scenarios, one assuming median climate damage and another assuming high climate damage. Missing country-level values were imputed with the corresponding OECD regional average. Only 49 countries have a national projection of their own, so for 2030 the fallback covers 39% of the world population and 96% of Africa’s.

As shown in Figure 2, the data is preprocessed in Python, stored in Parquet format and served via FastAPI. The browser interface uses HTML5, JavaScript, MapLibre, deck.gl and SVG charts.

The characteristics of the dataset dictate central design decisions. Instead of displaying raw values in tabular form, the system maps them to colour, height, tooltips and temporal controls. This follows the guideline in visual data mining that large datasets should be represented by meaningful models or summaries, since overloaded views of raw observations are hard to interpret [1, p. 14].

## 4 System Design

The system satisfies the following requirements: **R1** temperature exploration; **R2** humidity exploration; **R3** geographical and temporal zooming; **R4** 3D climate visualisation; **R5** guided climate storytelling; **R6** climate exposure with population and economic interpretation; and **R7** brushing for selected regions.

### R1 - Global Temperature Overview

This view shows temperature in a continuous heatmap at a global scale. Colour encoding was chosen because it supports rapid perception of large-scale spatial patterns, e.g., cooler high latitudes and warmer low latitudes. A time slider lets the user compare past, present and future conditions by changing month and year without leaving the map.

### R2 - Humidity Exploration

This view integrates relative humidity and blends colour and height in selected displays. This differentiates hot/dry from hot/humid environments, which differ in potential climate impact. In Figure 3, the hot and dry Sahara stays low while the humid tropics rise. Heat and humidity jointly determine the wet-bulb temperature used in **R6**.

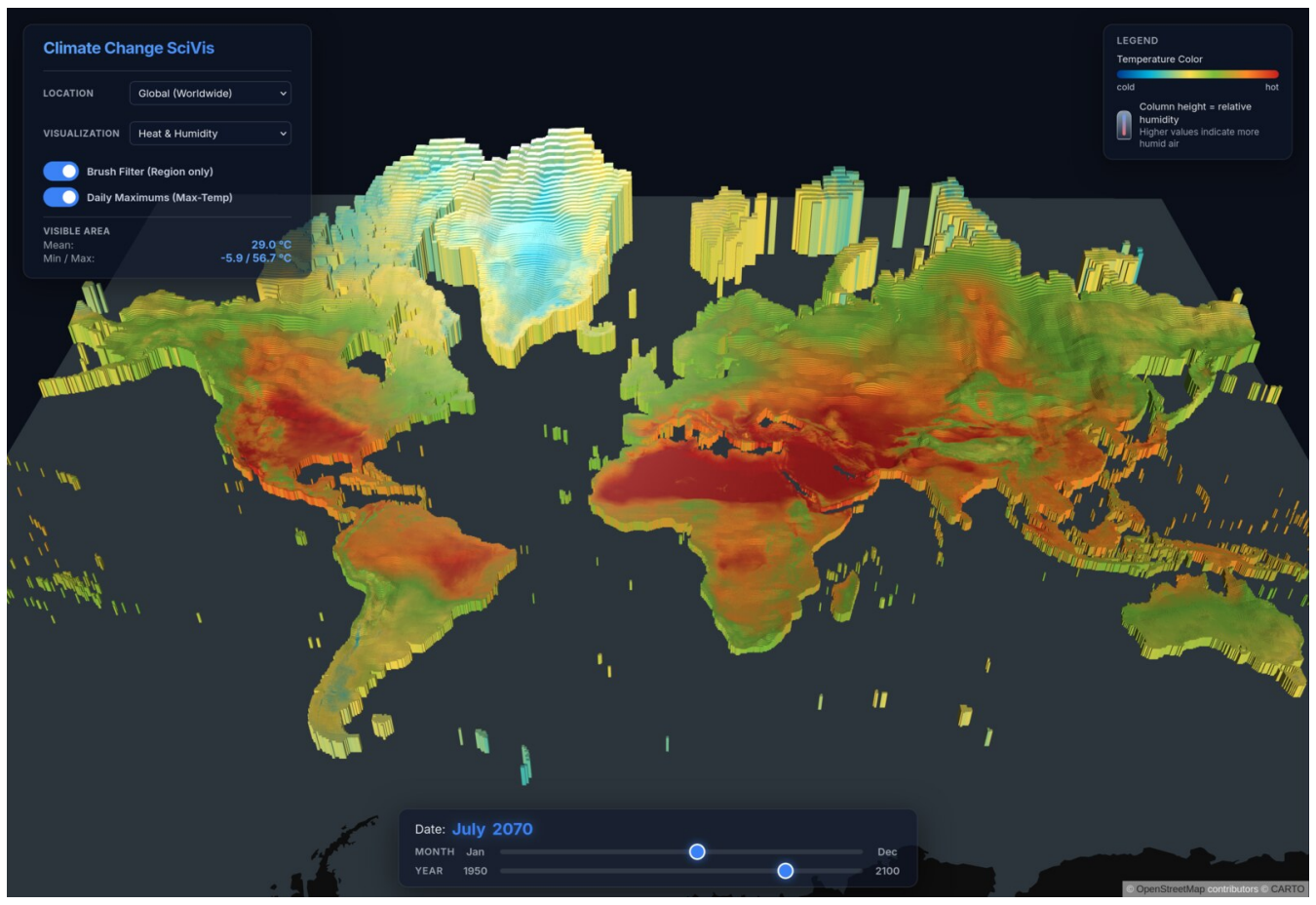

**Figure 3:** *Heat and humidity view for July 2070. Colour encodes the daily maximum temperature and column height the relative humidity.*

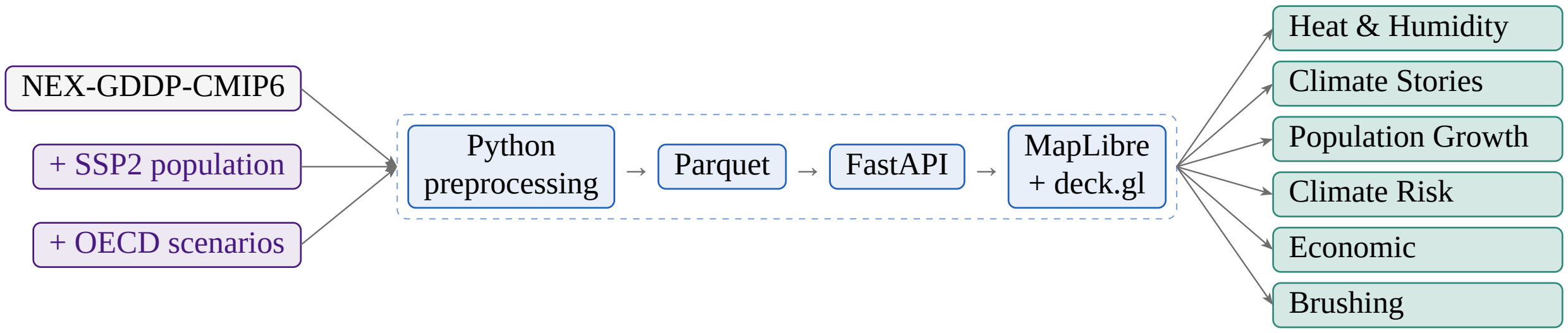

**Figure 2:** *Data pipeline from the data sources (left) through preprocessing, storage, serving and rendering (centre) to the six views (right). The population and economic data added to the climate archive are highlighted.*

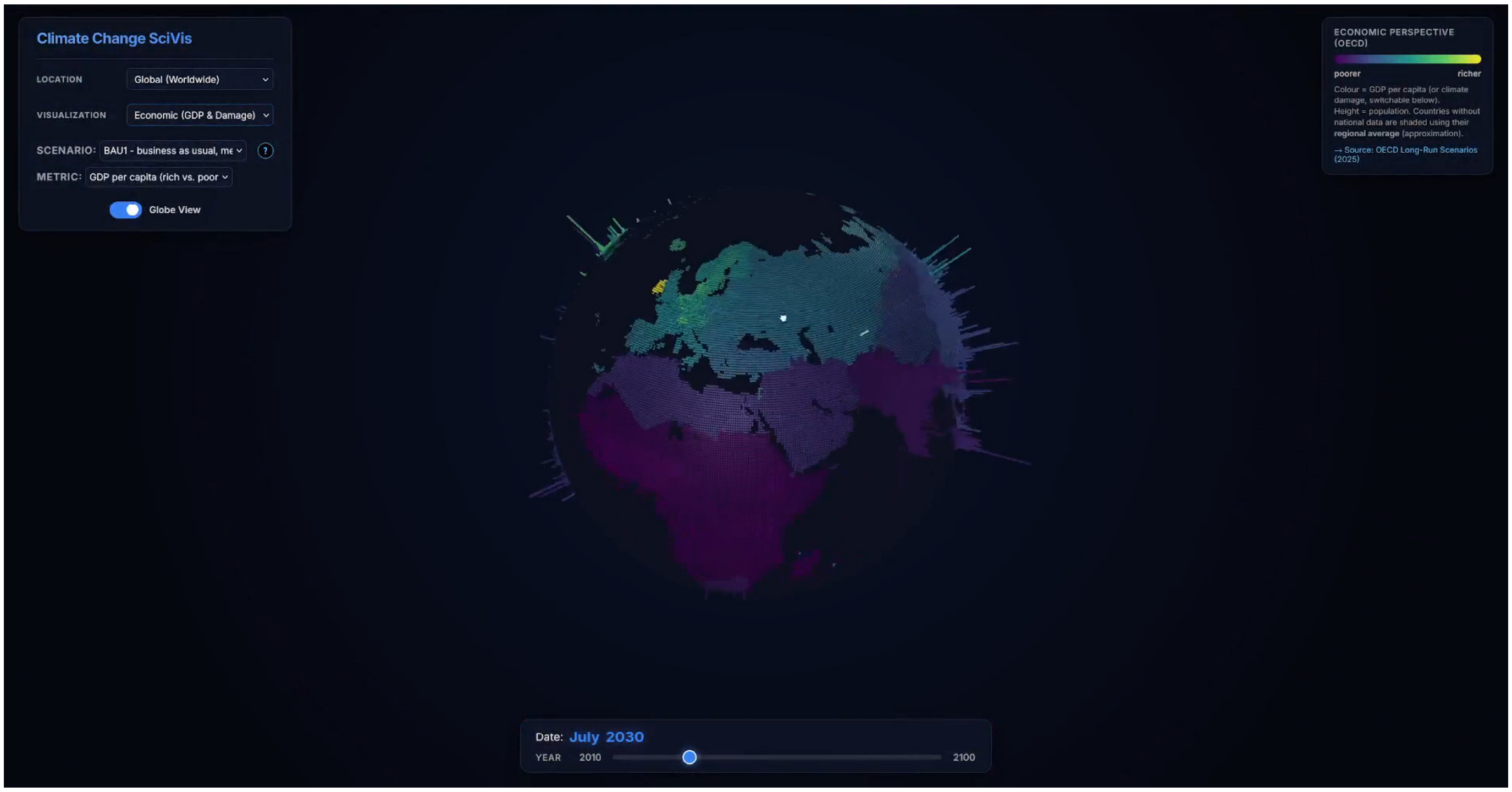

**Figure 4:** *3D climate visualisation, wide-angle globe view of the economic perspective for July 2030. Extrusion height encodes population while colour encodes the economic indicator, so hexagons that are both tall and strongly coloured mark regions where high population coincides with high economic exposure, a pattern the flat 2D map does not foreground as clearly.*

### R3 - Spatial and Temporal Navigation

Users can zoom geographically and temporally, switching between global, regional and local views while keeping the time dimension.

### R4 - 3D Climate Visualisation

This view extrudes the flat map to a multivariate 3D representation [19] and a globe perspective [21] (Figure 4). The height encodes data such as humidity, population, or risk indicators, and the camera can be adjusted to look at regional extremes. This can improve the perception of magnitude, but introduces potential occlusion. The 3D view therefore supplements the 2D map. This map stays available as a stable reference, which corresponds to the requirement to give direction and to avoid visual overload in complex 3D visual data mining [1, pp. 14, 28].

### R5 - Guided Climate Storytelling

Storytelling is realised as guided climate narratives. A side panel allows the user to select a story (Figure 5). The implemented stories cover global temperature increase, European warming trends, changing Canadian winter conditions, and humidity changes in the Amazon rainforest. A narrative card describes the current stage. The user can navigate forward, backward or exit the story. Unlike a fixed animation, the map, time slider and variable controls remain visible and interactive. The story cards give the user orientation, the next/back buttons guide the analytical path, and the predefined sequence provides a meaningful starting path through the data [2, pp. 112-113].

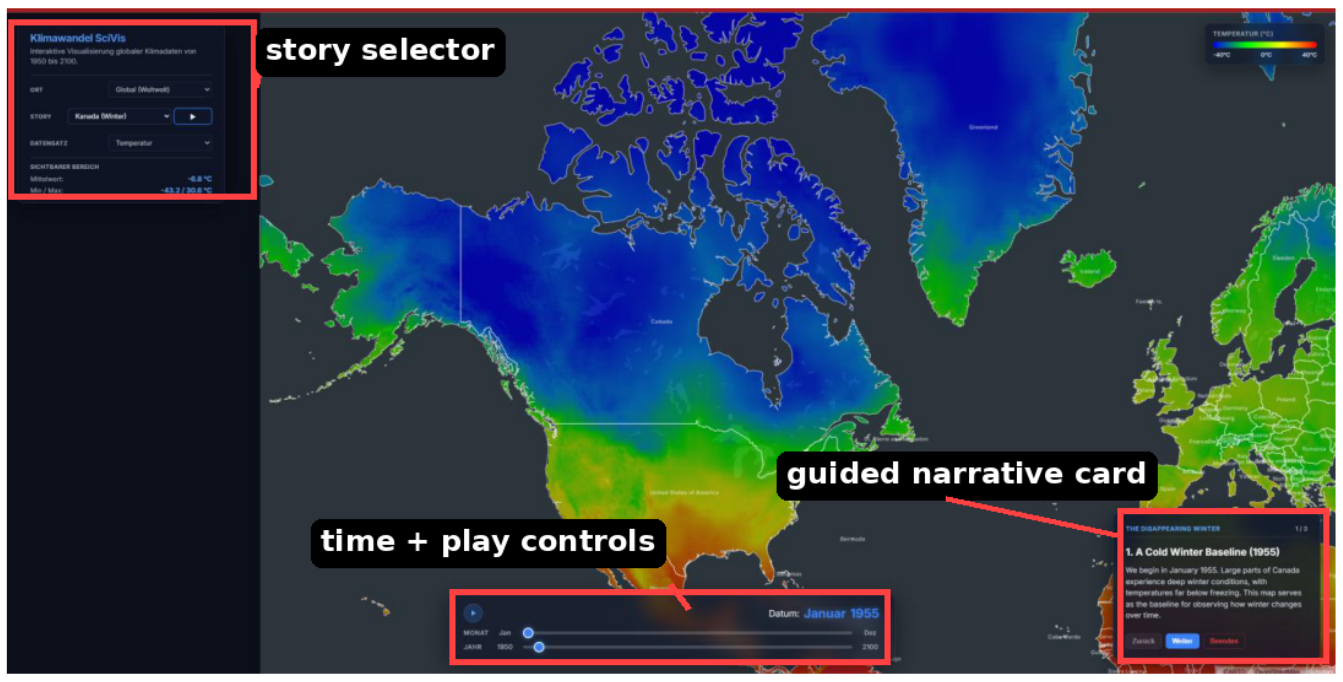

**Figure 5:** *Guided story perspective. The annotation highlights the story selector, time and play controls and the narrative card that explains the climate episode picked, while keeping the map dynamic.*

### R6 - Climate Exposure and Economic Perspective

This component addresses four sub-goals: analysing spatial-temporal population dynamics (**R6.1**), assessing physical climatic exposure (**R6.2**), evaluating long-term economic scenarios (**R6.3**), and providing localised details-on-demand (**R6.4**). All components share a 3D hexagonal grid; any spatial navigation (zooming, panning) or temporal filtering remains synchronised across all layers, enabling fluid transitions between demographic, climatic and economic perspectives.

Focusing on the **Demographic Dynamics View** (**R6.1**), the primary visualisation technique uses 3D hexagon height to encode absolute population size, while a diverging cool-to-warm colour scale represents population shrinkage and growth. For interaction, users employ a time slider to observe spatial-temporal shifts over decades. On the backend, demographic data processing involves spatially aggregating and interpolating datasets into the discrete grid structure.

The **Climatic Exposure View** addresses **R6.2**. It maintains the 3D population grid but shifts the visualisation technique to map wet-bulb temperatures to the colour scale, ranging from safe levels to lethal thresholds around 35°C [12]. Interactively, hovering over any hexagon (e.g., Lagos) triggers a tooltip (**R6.4**) that displays exact localised metrics, such as current population, wet-bulb temperature, and the specific increase since 2010. The wet-bulb temperature is computed from daily mean temperature and relative humidity with the approximation by R. Stull [15], and transferred to the population grid by nearest neighbour. It is evaluated on a single mid-July day per decade, so short-term variability remains and the hot season of the southern hemisphere is not covered.

Finally, an **Economic Impact Layer** (**R6.3**) visualises macroeconomic disparities by recolouring the grid. Interaction techniques allow users to seamlessly toggle between variables like GDP per capita (rich vs. poor regions) and anticipated climate damage, as well as switch between median (BAU1) and high (BAU2) climate damage scenarios.

To achieve this, each grid cell takes the OECD long-run projection of its country via ISO-3 codes, with missing national values imputed from regional aggregates.

### R7 - Brushing and Local Analysis

This component provides interactive region selection with local aggregation while keeping the global map context visible. The overall workflow follows a select-and-inspect principle. In selection mode, the user drags a rectangle to mark an area, and a summary panel reports aggregated values for the enclosed points. The selection stays fixed in geographic space, so panning or zooming the base map does not move or distort it; clicking the map or drawing a new rectangle clears the current selection, and turning selection mode off restores the plain map.

The visualisation builds on the same deck.gl point grid over a MapLibre base map used throughout the project. The selection rectangle is a persistent overlay that is decoupled from the map camera, which is what allows the marked area to remain stable while the user explores its surroundings. For interaction, we extended the default map controller so that, in selection mode, the left mouse button draws the selection while the right button is reassigned to panning; this lets the user reposition the world without losing the current selection. For the selected region and time step, the panel reports the urban/rural population split together with the average wet-bulb temperature, and moving the time slider updates these values across the time horizon (2010-2100), cf. Figure 6. This component deliberately relies on transparent spatial selection and aggregation, without automated modelling.

As a first stage, the decadal urban/rural population data is used directly, since it already lies on the same grid. A linked line chart comparing urban and rural temperature trends over time, illustrating the urban heat island effect, would be a natural extension, but requires a per-region temperature simulation and is therefore left as future work.

### Analytical Techniques

The analytical tools include data transformation, temporal aggregation, geographical projection, scenario filtering, and interactive visual exploration. These techniques suit the current use case, where the goal is transparency and sense-making. A future version may incorporate clustering of similar climate trends or automatic anomaly detection, but such approaches would need to remain inspectable and linked to the visual interface.

## 5 Use Cases

One use case is guided onboarding, where a user begins with the global temperature map and follows the story module through a cold winter baseline, later time steps and regional changes. The story closes the knowledge gap by showing the user where to look, what the time slider changes and why an area matters. This is particularly beneficial for inexperienced users who may not know which parameter to change first. The major takeaway from this walkthrough is that global climate data becomes more comprehensible than in a free-form dashboard when the interface integrates a stable map, a clear time control and brief explanatory text.

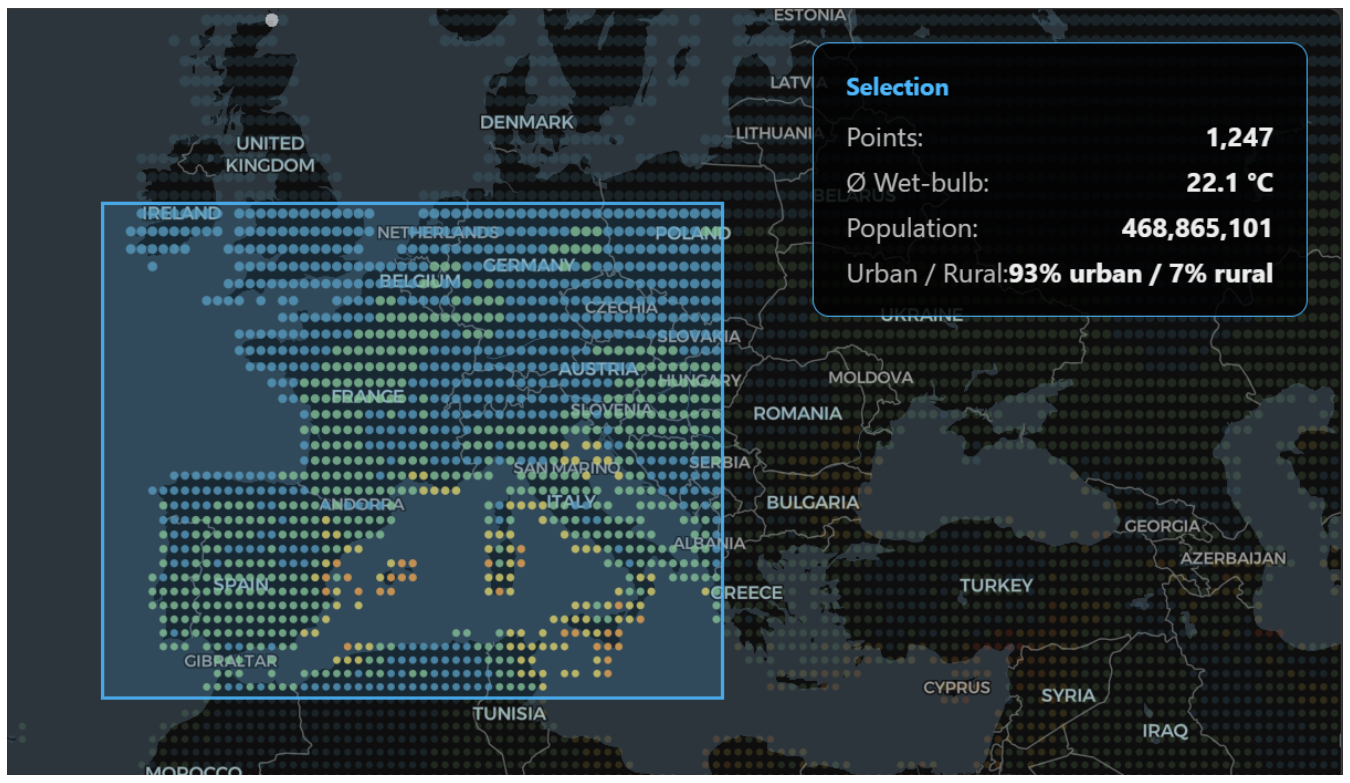

**Figure 6:** ***R7*** *brushing with a fixed rectangular selection over Western Europe. The selection persists while the map is panned, and the panel aggregates urban/rural population and average wet-bulb temperature.*

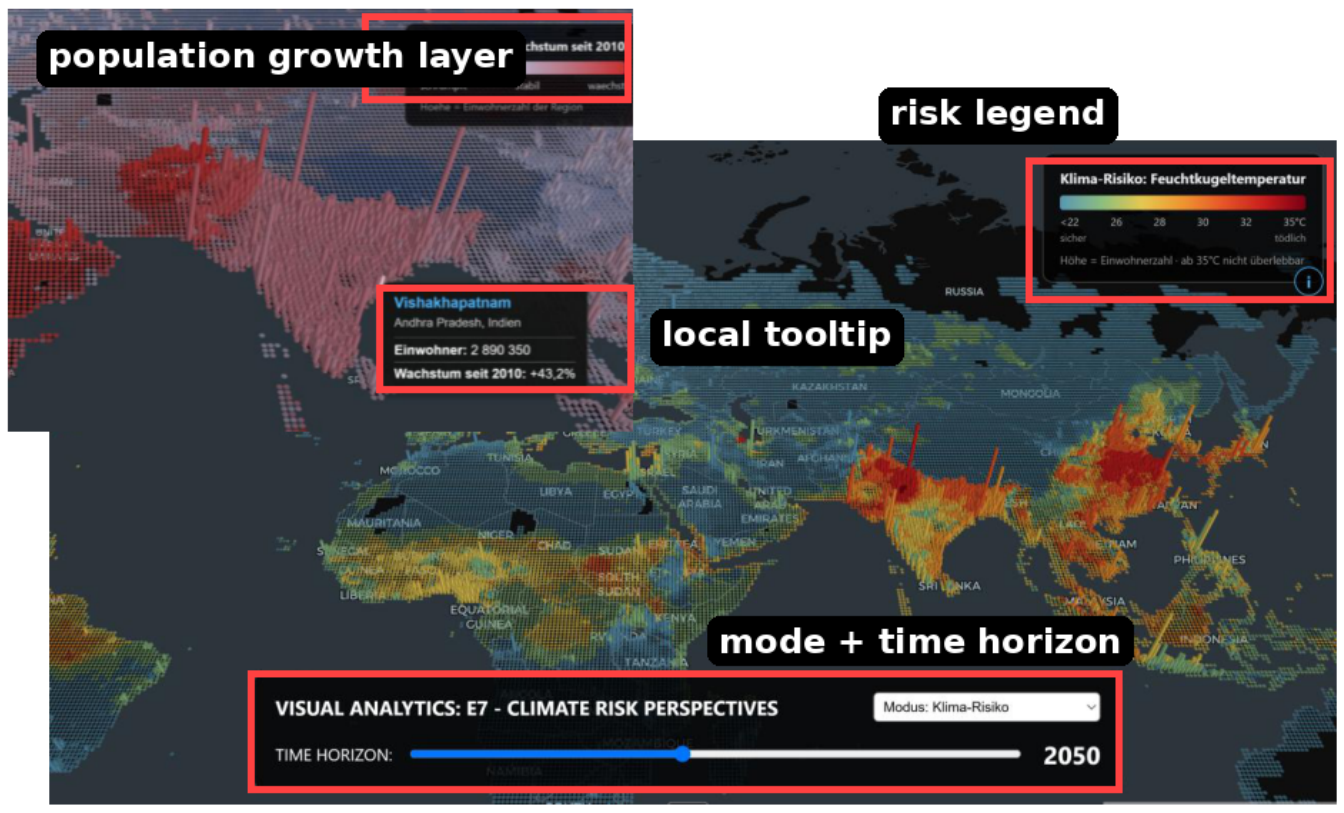

**Figure 7:** *Climate exposure display with annotated population-growth layer, local tooltip, risk legend and mode/time-horizon settings. The perspective allows for comparing climate risk and population exposure.*

Another use case is regional exposure comparison, where the user switches to **R6**, selects a future decade and compares heavily populated locations under high wet-bulb or population growth scenarios. In Figure 7, the annotated tooltip shows how a local city or region can be investigated while the surrounding pattern stays in view. The essential conclusion is a spatial relationship, with higher exposure where climate risk and population concentration coincide. This shows the value of combining social and climate variables in one view, since neither a climate map nor a population map alone would reveal it.

To quantify this relationship, Figure 8 aggregates the exposure data globally. These shares are our own calculations from the model results, i.e. the ACCESS-CM2 climate under SSP5-8.5 and the SSP2 population. The share of the world population at a wet-bulb temperature of at least 30°C grows from 4% in 2010 to 45% in 2100. This threshold is close to the critical value of about 30.6°C that Vecellio et al. measured for young, healthy adults in humid conditions [17]. The direction agrees with independent studies. Mora et al. project that the share of the world population exposed to deadly heat on at least 20 days per year rises from about 30% to about 74% by 2100 under growing emissions [6], and Coffel et al. expect a five- to tenfold increase in population exposure to wet-bulb temperatures that exceed recent deadly heat waves [3]. The metrics differ, so only the trend is comparable. As our values rest on one model and one July day per decade, individual decades fluctuate, and local peaks of up to 39°C need caution.

The final use case demonstrates local climate analysis through interactive region selection (Figure 6). After identifying an interesting global pattern, the user can focus on a specific geographic area and inspect aggregated information for that region. This allows users to verify whether visual patterns observed at the global scale are also reflected in local data characteristics.

For example, a user can investigate how population concentration and climate exposure interact in a selected region and compare these findings with broader spatial trends. Instead of replacing the global overview with isolated statistics, the interaction preserves geographic context and connects visual exploration with quantitative evidence.

## 6 Conclusion

Ultimately, effective climate visual analytics relies on well-managed transitions across scales. A compelling system is more than a visually appealing map; it must enable users to move from a global overview to regional comparisons, local detail and narrative explanations.

The visual analytics approach suits this setting because it integrates human pattern recognition with interactive controls and computational preparation. The map rapidly reveals broad patterns, the slider and zoom support comparison, the 3D view adds an additional perspective, the exposure layer ties climate to society, the storytelling module provides direction and brushing delivers local evidence.

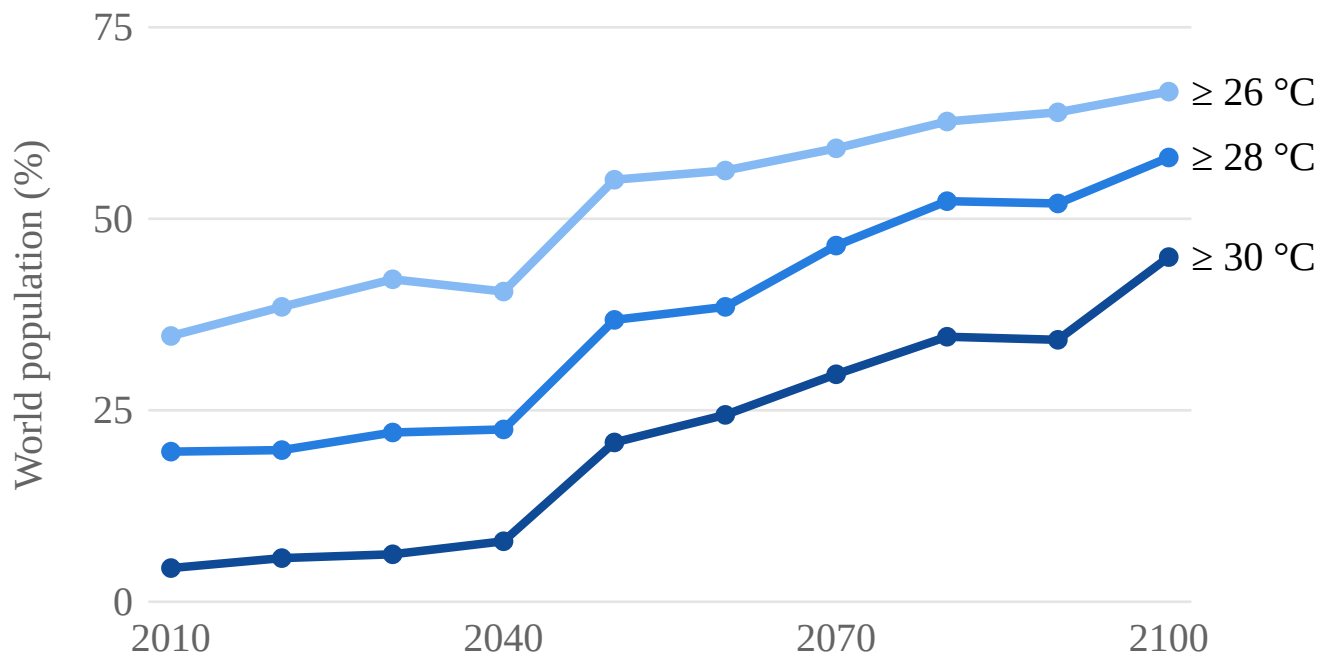

**Figure 8:** *Share of the world population at or above three wet-bulb temperatures on one mid-July day per decade. Own calculations from the model results (ACCESS-CM2, SSP5-8.5 climate and SSP2 population).*

The main contribution of the system is therefore the interplay of its components, which are linked by the same map, the same temporal frame and the same conceptual progression from overview to detail. Temperature alone indicates where it is hot. Humidity characterises the nature of that heat. Population exposure identifies who might be affected (Figure 8). Brushing lets the user examine a particular location and back the visual impression with a numeric aggregate. Together, they turn static climate data into an exploratory analytical workflow.

This composition supports different usage strategies. An exploratory user may begin with the time slider, mode selection and camera controls. A less experienced user might instead start with the guided story and leave it once a section appears interesting. This dual design positions the tool as a public science communication approach. Guided narratives lower the entry barrier for lay audiences, while the data and controls remain accessible for verification and deeper analysis.

At the same time, the prototype has limitations. 3D views attract attention but can occlude data when used without a stable 2D reference. Storytelling can guide users, but it should not replace open-ended discovery. Economic interpretations must be presented with caution and transparency, as they rest on additional assumptions. The exposure view pairs SSP5-8.5 climate with SSP2 population, so its results describe a high-emission climate on a middle-of-the-road demographic path. Many poor and strongly affected countries, above all in Africa, carry only a regional OECD value, which limits comparisons between poor and rich countries.

Overall, the prototype demonstrates a usable visual analytics approach for exploring and communicating climate change, with an overview first, guided paths for novices, and interactive local details for analysis. In this way, it can serve not only analysts but also educators, journalists and the interested public in forming an evidence-based picture of a changing climate.

## Acknowledgments

The authors used Claude to help with the code implementation and with language polishing of the manuscript.

## Glossary

***BAU1* – Business-As-Usual Scenario 1**
***BAU2* – Business-As-Usual Scenario 2**
***CMIP6* – Coupled Model Intercomparison Project Phase 6**
***GDDP* – Global Daily Downscaled Projections**
***GDP* – Gross Domestic Product**
***ISO-3* – ISO 3166-1 Alpha-3**
***NEX* – NASA Earth Exchange**
***OECD* – Organisation for Economic Cooperation and Development**
***SSP* – Shared Socioeconomic Pathway**
***SSP2* – Shared Socioeconomic Pathway 2**